\documentclass[conference]{IEEEtran}
\IEEEoverridecommandlockouts
\usepackage{cite}
\usepackage{amsmath,amssymb,amsfonts}
\usepackage{algorithmic}
\usepackage{graphicx}
\usepackage{textcomp}
\usepackage{xcolor}
\usepackage{stfloats} 
\def\BibTeX{{\rm B\kern-.05em{\sc i\kern-.025em b}\kern-.08em
    T\kern-.1667em\lower.7ex\hbox{E}\kern-.125emX}}
\begin{document}

\title{A BiGaN CSI Drive with Modular Construction for a High-speed Motor
}

\author{\IEEEauthorblockN{Devinda A. Molligoda, Nail Tosun, Xu Deng, and Barrie C. Mecrow}
\IEEEauthorblockA{\textit{Electrical Power Group, Newcastle University} \\
\textit{Newcastle upon Tyne, United Kingdom}\\
devinda.molligoda@newcastle.ac.uk}
}

\maketitle

\begin{abstract}
Current source inverters (CSIs) offer inherent motor-friendly output voltage waveforms, eliminating the $dv/dt$ filter required in voltage source inverter (VSI) drives, but the reverse voltage blocking requirement of CSI switches has historically limited their adoption. 
Monolithic bidirectional GaN (BiGaN) switches resolve this at the device level, enabling a single-package four-quadrant switch with no series diode penalty. This paper exploits a further property of the CSI: because its commutation is lateral rather than along the half-bridge leg as in VSI, a three-phase drive can be built from two identical single-cell PCBs. 
The layout yields three near-symmetric commutation loops (an 11\% extracted spread), whose Q3D-extracted inductances are validated by a double pulse test (DPT), with predicted and measured ringing frequencies agreeing to within 5\% (inferred inductances within 10\%). Guided by the validated model, restoring continuous return planes beneath the top-cooled devices reduces the extracted loop inductances to 3.1--5.1\,nH, and relocating the commutation capacitors further reduces them to 2.8–4.3\,nH.
The assembled modular drive is demonstrated driving a small, high-speed 100\,W permanent magnet synchronous motor (PMSM) at 100\,krpm. 
\end{abstract}


\section{Introduction}
VSIs and CSIs represent the two dominant converter topologies for variable-speed motor drive systems. The VSI employs a capacitive DC link and produces a voltage-controlled output, making it the more widely adopted topology due to its simplicity \cite{CSI_rebirth, nain2025}. However, the drive towards fast switching, adopted to reduce passive component sizes, introduces high $dv/dt$ at the motor terminals in VSIs, causing overvoltage due to cable reflections, elevated voltage stress on stator winding insulation, and bearing currents, typically requiring a $dv/dt$ output filter \cite{persson1992transient, vonjouanne1997design, busse1997bearing}. In contrast, the CSI uses an inductive DC link and delivers a current-controlled output, with the output capacitors producing inherently smooth, continuous voltage waveforms at the motor terminals \cite{Dai2018CSIvsVSI, Torres2021CSIIMD, Wiechmann2008Eff}. 

Despite its advantages, the CSI is not widely used, mainly because of the reverse voltage blocking requirement of the switch. 
The monolithic BiGaN switch 
enables four-quadrant operation from a single device. By controlling both gates, the switch can block voltage in either direction, eliminating the need for a series diode or a back-to-back device configuration \cite{morita2007, infineon2025}. This halves the switch count in the power stage and removes the forward voltage drop of the series diode, directly reducing conduction losses. 
These characteristics make monolithic BiGaN a natural fit for high-speed motor drives where high fundamental frequencies demand fast, low-loss switching.  

\begin{figure}[t]
	\centering
	\includegraphics[width=\columnwidth]{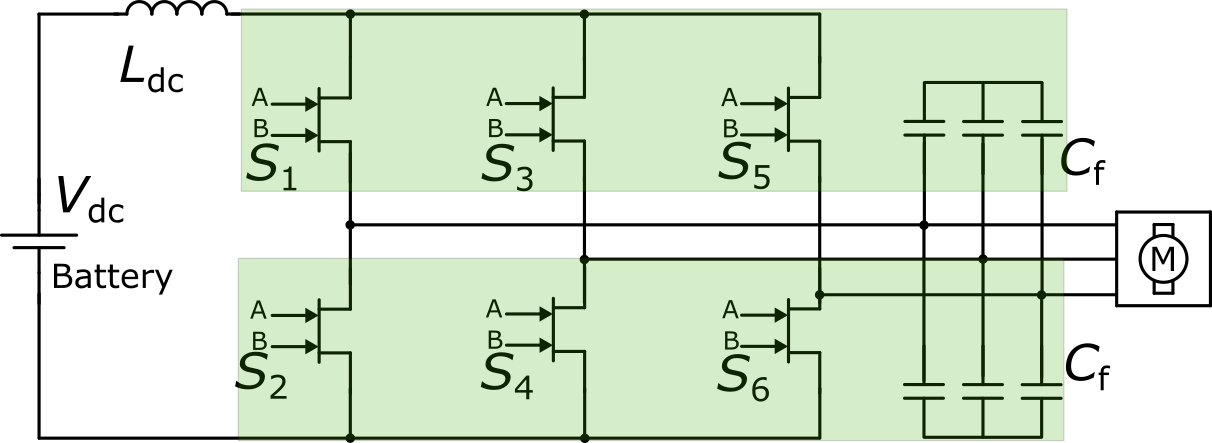}
	\caption{A CSI drive using monolithic BiGaN switches with a modular construction.}
	\label{topology_fig}
\end{figure}

\begin{figure*}[!t]
	\centering
	\includegraphics[width=0.7\textwidth]{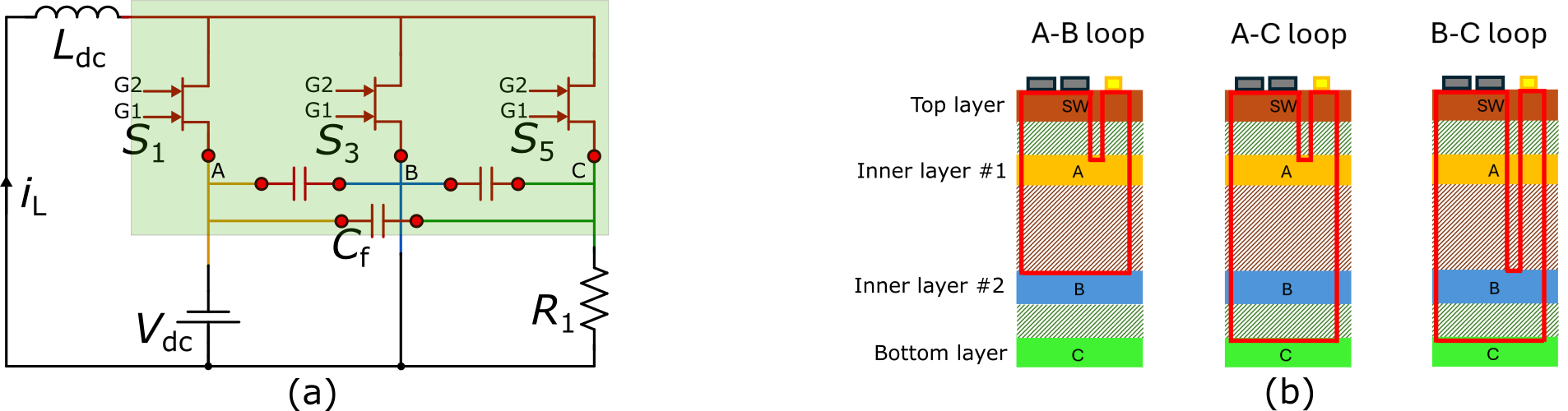}
	\caption{The DPT circuit: (a) a PCB module (shaded) with three BiGaN switches, colour-coded by copper layer: the Vdc switch node on the top layer, and phases A, B and C on inner layer 1, inner layer 2 and the bottom layer; dots denote vias/pads, black lines are external connections. (b) Cross-section of the three commutation loops.}
	\label{DPT_n_PCBcross_fig}
\end{figure*}

Low commutation-loop inductance $L$ is critical for fast switching, as it limits the $L\,di/dt$ voltage overshoot and ringing at each transition. Several recent efforts on monolithic-BiGaN current source converters are most closely related to this work. Nain \emph{et al.}~\cite{nain2022commutation} comparatively evaluate CSI commutation-cell PCB layouts for first-generation 600\,V/140\,m$\Omega$ devices in Ansys~Q3D and show that a top-cooled package enables a largely vertical commutation loop; that study is, however, a simulation-based layout comparison, hardware-verified only on a bottom-cooled cell with an impedance analyser, and no complete drive is realised. Torres \emph{et al.}~\cite{Torres2021CSIIMD} demonstrate a 3\,kW integrated CSI drive, but the focus is on four-quadrant commutation methods and efficiency, and the prototype employs hybrid (discrete) four-quadrant switches rather than a monolithic BiGaN device. Nain \emph{et al.}~\cite{nain2025} introduce a synergetic, loss-optimal control for a back-to-back AC--AC CSI, again with first-generation devices, addressing modulation and system efficiency rather than power-loop layout. In \cite{ref_stony}, the authors optimise a three-phase CSI commutation loop with a geometrically symmetric $Y$-shaped vertical layout, and push complexity into the inter-cell busbar connections. They extend this to a complete CSI formed from two switching halves of paralleled discrete GaN devices, reaching 2.96\,nH extracted (3.98\,nH measured), and compare horizontal and vertical stacking of the halves on a resistive load up to 100\,V \cite{hassan2024jestpe}. Unlike symmetry-by-geometry, this paper uses symmetry-by-return-plane-coupling. The present design uses a single monolithic BiGaN device per switch and keeps the switches laterally arranged while the commutation loop is vertical and plane-coupled through a continuous $V_{DC}$ return plane, so that the lateral separation between switches costs less inductance and near-symmetric loops (an 11\% extracted spread) are obtained.

In this paper, we construct a CSI drive with monolithic BiGaN switches (IGLT65R055B2). Then, a PCB layout is presented for the upper half of the CSI, which also serves as the test board for the DPT. The stray inductance of this layout is extracted in Ansys Q3D and subsequently validated against the DPT measurements. Because CSI commutation is lateral, the bridge splits into two identical single-cell PCBs, which together form the modular drive of Fig.~\ref{topology_fig}. In a practical drive, a DC–DC stage between the DC source and the CSI would regulate the DC-link current, providing the voltage step-down needed at start-up. Here, this stage is omitted for simplicity: a laboratory DC supply feeds the CSI directly through $L_\mathrm{dc}$.

\section{Simulation Results}

\begin{figure}[!t]
	\centering
	\includegraphics[width=\columnwidth]{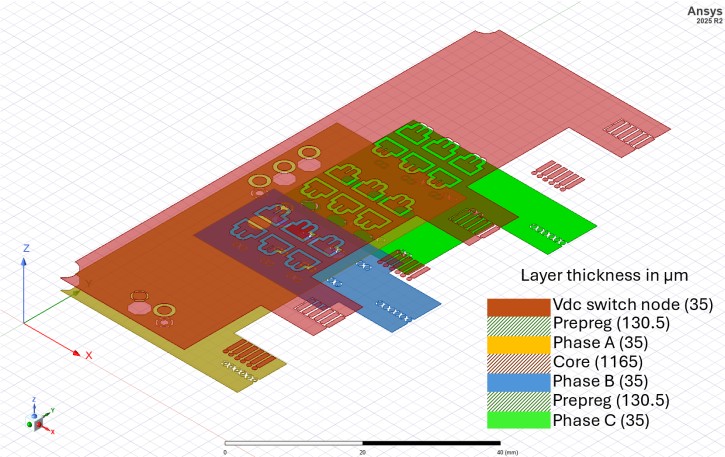}
	\caption{The layer stackup of the 4-layer PCB, with 1\,oz copper in all layers.}
	\label{PCB_layer_stackup_fig}
\end{figure}

The PCB forming one half of the CSI is illustrated in Fig.~\ref{DPT_n_PCBcross_fig}a, colour-coded by copper layer. The node common to the three switches and the DC-link inductor is routed on the top layer, while the phase nets A, B and C are each assigned to a dedicated layer: inner layer 1, inner layer 2 and the bottom layer, respectively. The line-to-line commutation capacitors are mounted on the top layer and connect to their phase layers through vias. Consequently, every commutation loop closes through the top layer and the two phase layers involved (Fig.~\ref{DPT_n_PCBcross_fig}b), so its vertical extent, and hence its inductance, is set by the dielectric separations between those layers in the stackup (Fig.~\ref{PCB_layer_stackup_fig}). 

The stray inductance of the three commutation loops was extracted using Ansys Q3D Extractor (quasi-static AC resistance/inductance solution). The PCB layout was exported from Altium in ODB++ format and imported into the 3D layout environment, where the geometry was reduced to the nets forming the commutation loops. In the extracted 3D model, the bidirectional switches were idealised as copper shorts bridging their Source1--Source2 terminal rows, representing the on-state devices, and each loop was excited by a source--sink pair defined on the pads of the central line-to-line commutation capacitor footprint. The AC solution was computed at 20\,MHz, representative of the spectral content of the commutation transients, where the skin depth ($\approx$15\,$\mu$m) is less than half the copper thickness (35\,$\mu$m) and the extracted inductance no longer varies appreciably with frequency; a verification solve at 50\,MHz changed the extracted values by less than 0.5\%. The extracted values therefore represent the PCB contribution to the commutation loop; the package inductance of the two devices and the ESL of the commutation capacitor add to these values in the complete circuit.

The stray inductances of the three commutation loops were recorded as 15.92\,nH, 17.08\,nH, and 17.66\,nH for the loops A--B (with $S_1$ and $S_3$), A--C (with $S_1$ and $S_5$), and B--C (with $S_3$ and $S_5$), respectively, and the three loops show an 11\% spread (max to min).


Each loop closes through two vertical excursions from the return plane to its two phase layers (Fig.~\ref{DPT_n_PCBcross_fig}b), so its inductance scales with the sum of the two dielectric separations. 
Since phases A, B, and C lie progressively deeper in the stackup, this predicts $L_\mathrm{AB} < L_\mathrm{AC} < L_\mathrm{BC}$, confirmed by the Q3D values. 
Loop~B--C exhibits the highest inductance despite switches B and C being physically adjacent, as it involves the two deepest phase layers.

\begin{figure*}[!t]
	\centering
	\includegraphics[width=\textwidth]{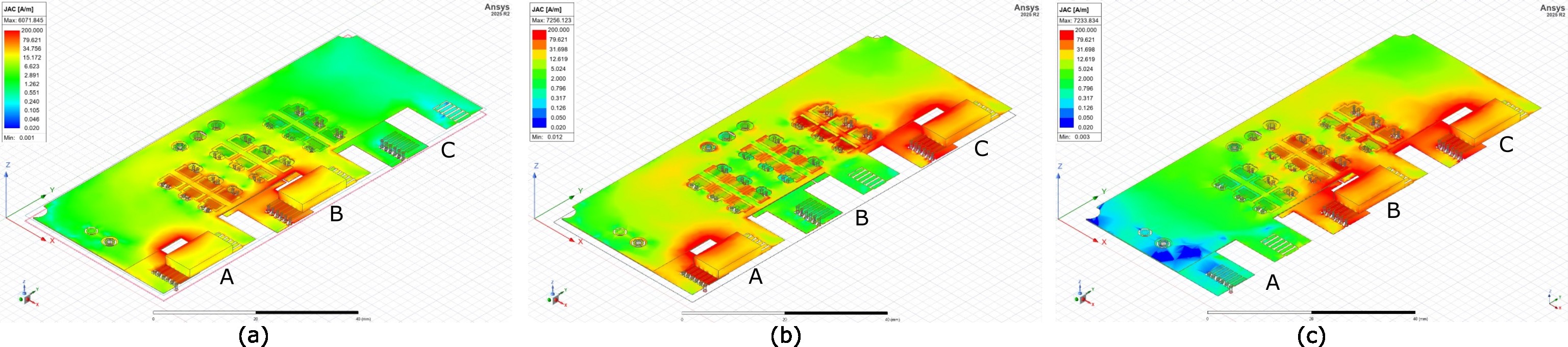}
	\caption{Simulated surface current distribution at 20\,MHz for (a) loop~A--B, (b) loop~A--C, and (c) loop~B--C.}
	\label{Powerloop_SurfCurrent_fig}
\end{figure*}

Because the continuous return plane keeps the outbound and return currents coupled along the lateral runs, the lateral separation of the switches contributes only weakly to the loop inductance. This is consistent with the extracted surface current distributions in Fig.~\ref{Powerloop_SurfCurrent_fig}, where the return current in the $V_{DC}$ plane concentrates directly above the active phase conductors. This behaviour contrasts with the predominantly lateral commutation loops reported in \cite{nain2022commutation} for bottom-cooled packages, in which thermal-via arrays beneath the devices prevent vertical loop closure and the loop inductance is instead governed by the lateral loop length, penalising the A--C loop that spans two switch positions. The top-cooled TOLT package used here leaves all copper layers beneath the devices available for the commutation current, so the loop geometry is vertical and plane-coupled, and the residual asymmetry is determined mainly by the phase-layer assignment within the stackup. However, since Rogowski coils were used in the experiment for current measurement, the copper areas beneath the devices were not used, which leaves room for improvement in the return paths (Section~\ref{sec:improvement}).

\section{Experimental Results}
\subsection{Double Pulse Test}
The DPT for a CSI module differs fundamentally from that of a VSI. In a VSI DPT, a voltage source (large capacitor) is applied across a half-bridge, and a single switch is pulsed to build current in a load inductor; the forbidden event is a short-circuit across the DC bus. In a CSI DPT, the source is a current-fed inductor and the forbidden event is an open-circuit; there must always be a conduction path. Consequently, the CSI DPT tests not a single-switch switching event but a lateral commutation between two switches in the same half.

\begin{figure}[!t]
	\centering
	\includegraphics[width=\columnwidth]{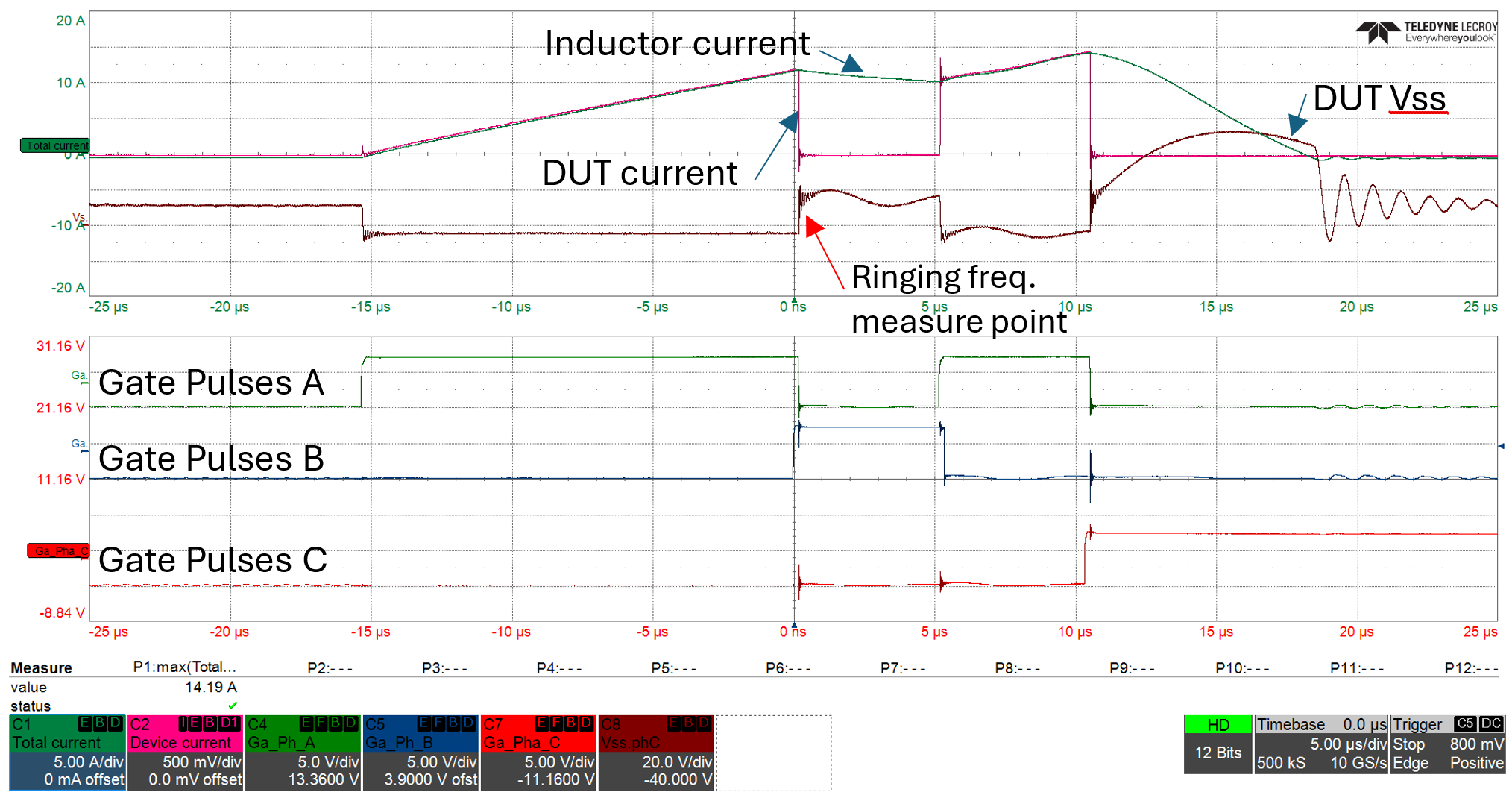}
	\caption{DPT pulse sequence and measured waveforms.}
	\label{PulseWaveformRinging_fig}
\end{figure}

The DPT circuit, shown in Fig.~\ref{DPT_n_PCBcross_fig}a and following the method proposed in \cite{riegler2023novel_DPT}, comprises three BiGaN switches ($S_1$, $S_3$, $S_5$) with their gate drivers and output commutation capacitors. The pulse sequence, shown in Fig.~\ref{PulseWaveformRinging_fig}, proceeds as follows. First, $S_1$, the device under test (DUT), is turned on for 15\,$\mu$s, allowing the DC-link inductor current to rise to approximately 10\,A through phase~A. $S_3$ is then activated with a 200\,ns overlap, commutating the current laterally from phase~A to phase~B. During this commutation interval the inductor is momentarily disconnected from the source, so the current remains approximately constant rather than continuing to rise. $S_1$ is then turned on again with an overlap, reconnecting the source and allowing the inductor current to increase further.
Finally, $S_5$ is activated with an overlap, commutating the current to phase~C and discharging the inductor.

The experiment in Fig.~\ref{PulseWaveformRinging_fig} was first performed with $S_1$ as the DUT and $S_3$ as the freewheeling leg (to measure the A--B loop). It was then repeated twice more: first changing the freewheeling leg to $S_5$ while keeping the DUT at $S_1$ (to measure the A--C loop), and then changing the DUT to $S_3$ while keeping the freewheeling leg at $S_5$ (to measure the B--C loop). Each experiment required rewiring of the DC source, the resistor and the gate pulses accordingly. Together, these three experiments make it possible to validate the stray inductance of all three loops extracted from the Q3D simulation.
In each case, the ringing frequency of the commutation from the DUT turn-off to the freewheeling leg was recorded, as this transition gives the most pronounced ringing on the measured $V_\mathrm{SS}$.

\begin{figure}[!t]
	\centering
	\includegraphics[width=\columnwidth]{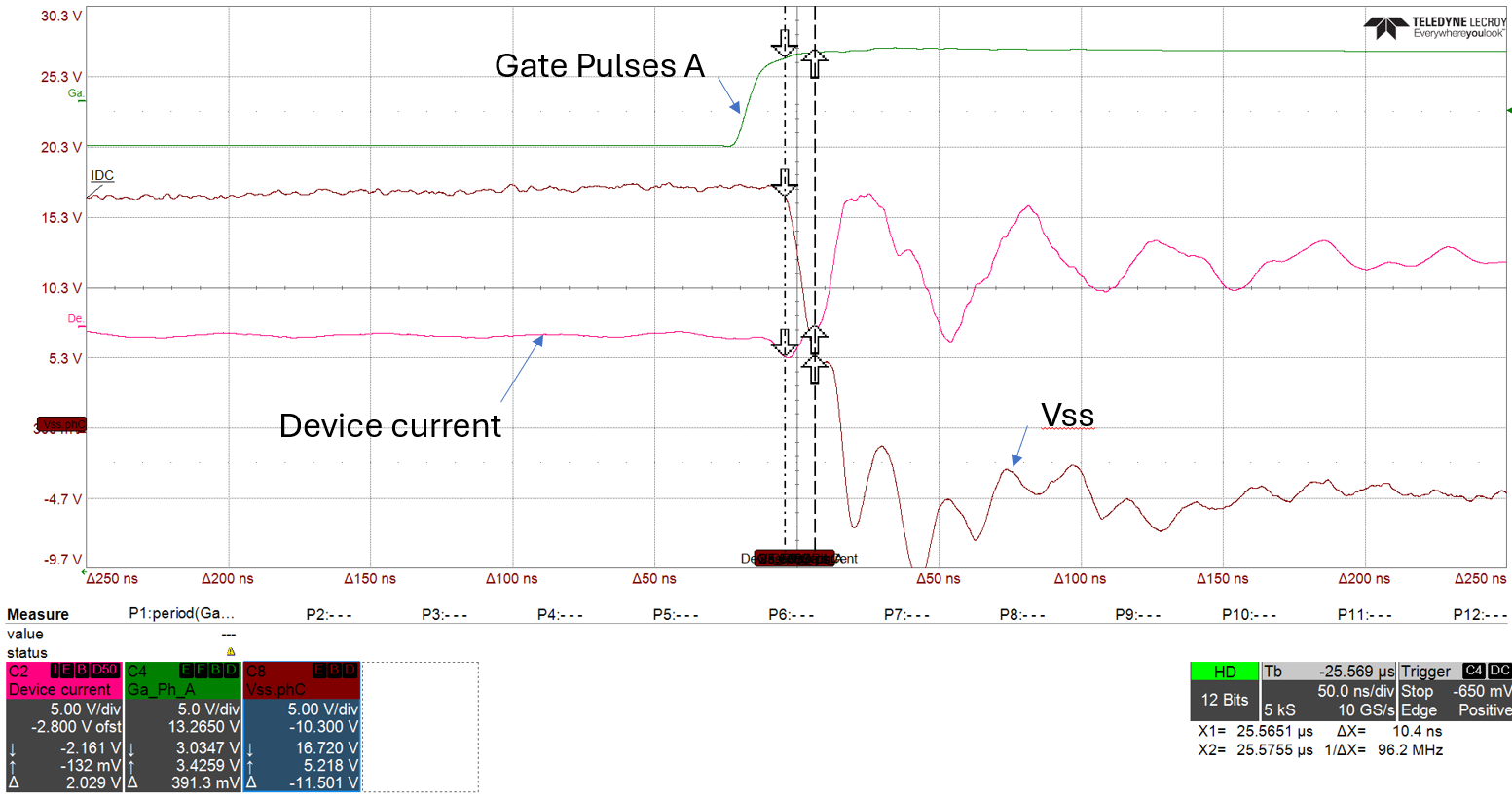}
	\caption{BiGaN turn-on during the DPT.}
	\label{TurnON_fig}
\end{figure}

\begin{figure}[!t]
	\centering
	\includegraphics[width=\columnwidth]{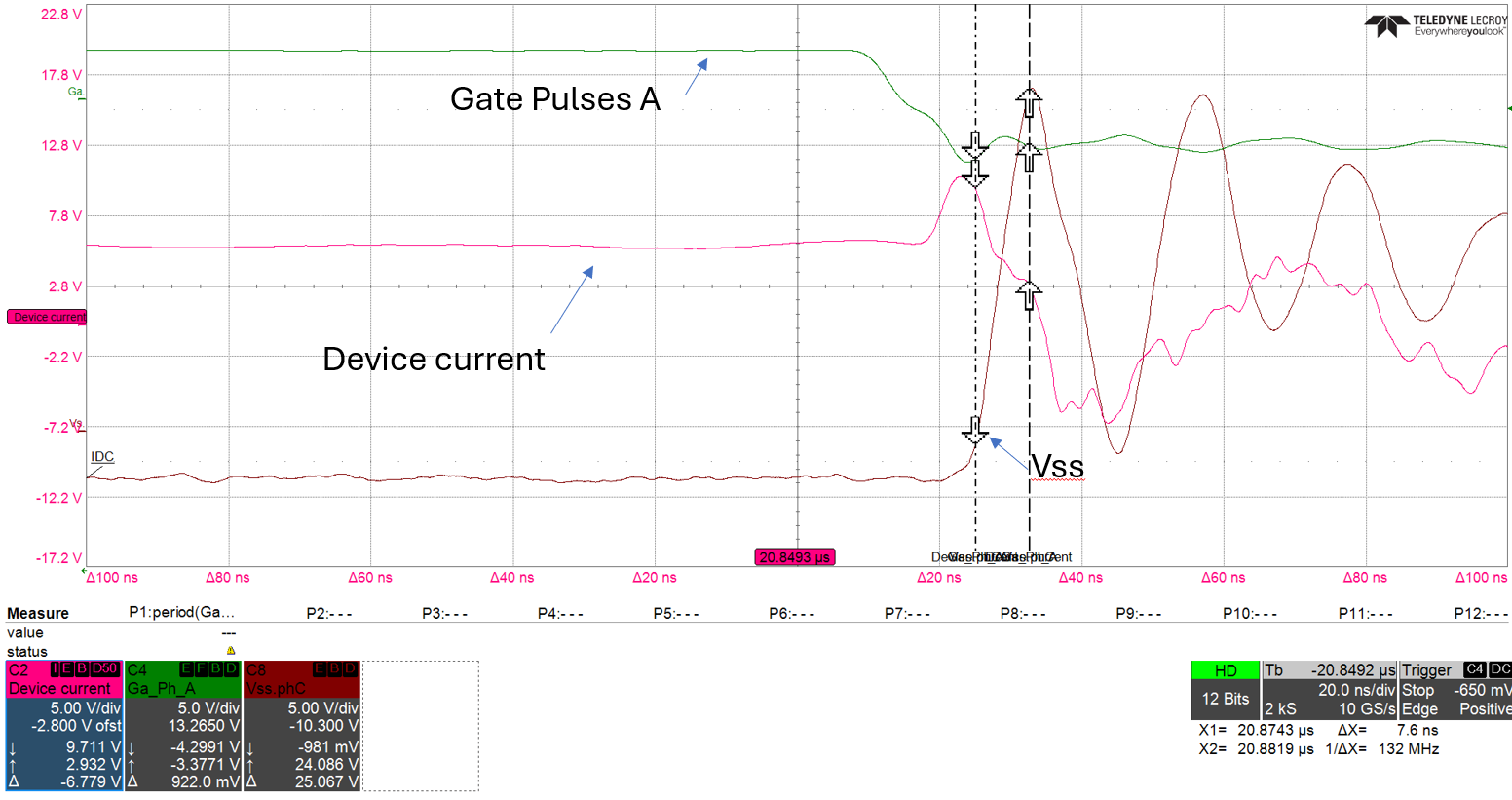}
	\caption{BiGaN turn-off during the DPT.}
	\label{TurnOFF_fig}
\end{figure}

The turn-on and turn-off switching events are illustrated in Figs.~\ref{TurnON_fig} and~\ref{TurnOFF_fig}, respectively. The turn-on $dv/dt$ is 1.1\,V/ns and the turn-off $dv/dt$ is 3.3\,V/ns. As the target switching frequency was 200\,kHz, these slew rates were adequate to operate the switches, even at low duty cycles, since the DC-link voltage was low. The datasheet rates the device for $dv/dt$ up to 40\,V/ns \cite{infineon2025}. The BiGaN switch used is the top-cooled Infineon IGLT65R055B2, and the test pulses were generated using a Texas Instruments C2000 TMS320F28379D controller. The device current was measured using a Rogowski coil (PEM CWTUM/03/B), which has a bandwidth limit of 30\,MHz; hence the measured device current slew rate may not represent the actual $di/dt$. Due to the low operating voltage relative to the device rated voltage, and the current probe bandwidth limit, the switching losses are not analysed in this paper. Instead, the focus of the DPT was to characterise the device behaviour and the stray inductance of the PCB, which limits the high-frequency operation of the wide-bandgap (WBG) device.

\begin{figure*}[!t]
	\centering
	\includegraphics[width=\textwidth]{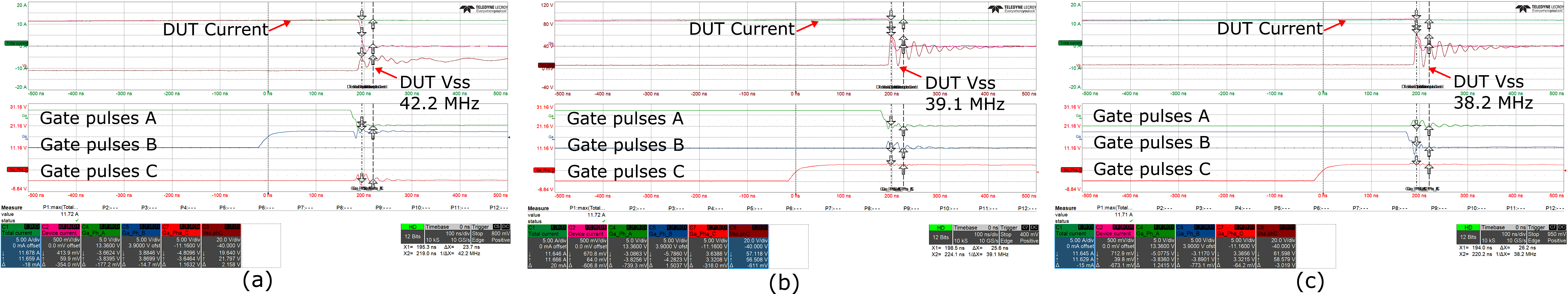}
	\caption{Measured DUT $V_\mathrm{SS}$ ringing frequencies for (a) loop~A--B with $S_1$ as DUT and $S_3$ in the freewheeling leg, (b) loop~A--C with $S_1$ as DUT and $S_5$ in the freewheeling leg, and (c) loop~B--C with $S_3$ as DUT and $S_5$ in the freewheeling leg.}
	\label{DPT_ringing_results_fig}
\end{figure*}

\begin{figure}[!t]
	\centering
	\includegraphics[width=\columnwidth]{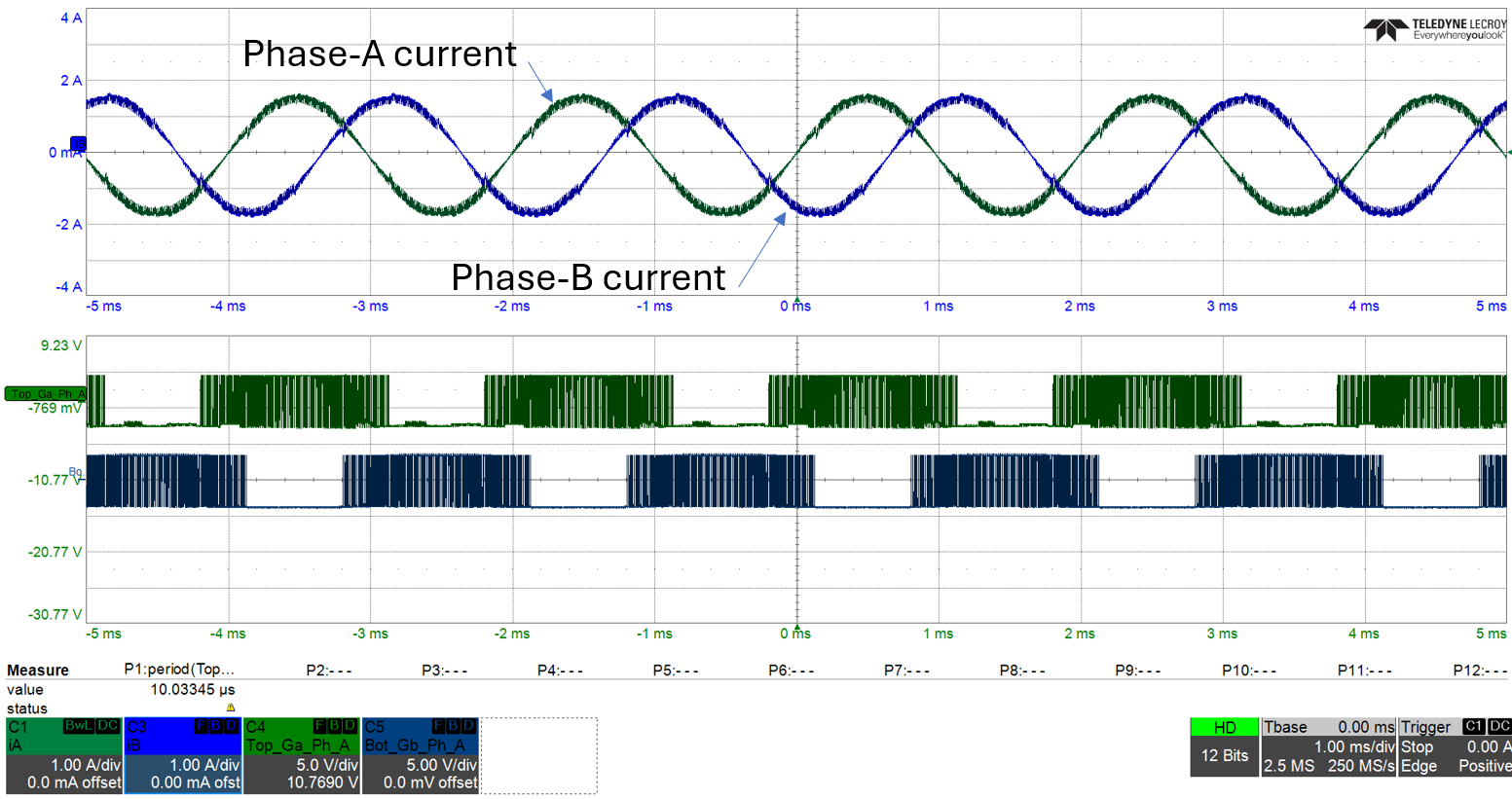}
	\caption{The BiGaN CSI drive tested with a resistive load, using carrier-based PWM.}
	\label{RloadTest_fig}
\end{figure}

\begin{figure*}[!t]
	\centering
	\includegraphics[width=\textwidth]{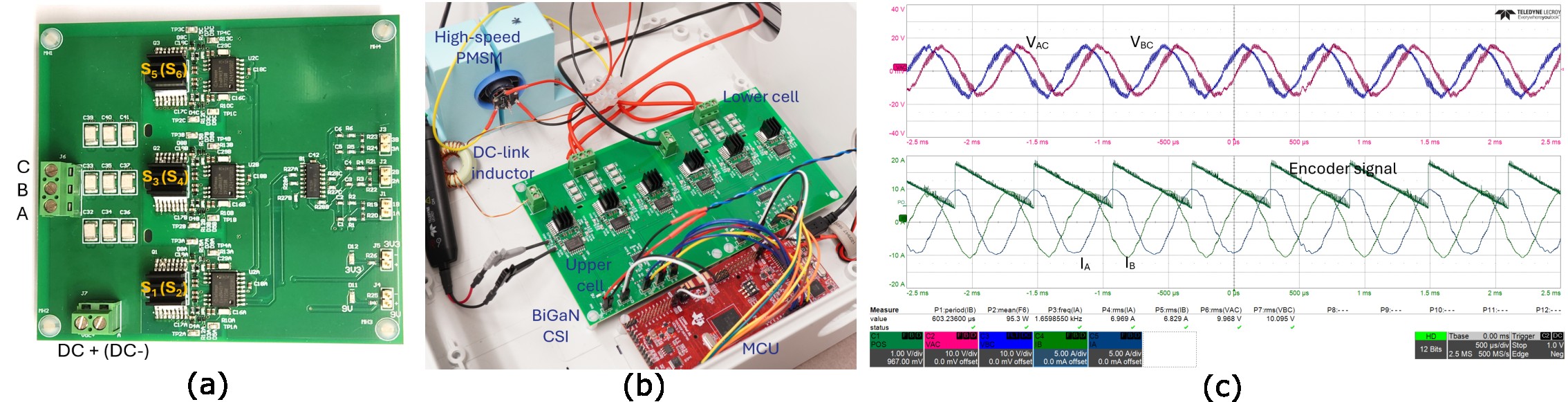}
	\caption{The top-cooled BiGaN CSI drive: (a) one of the two identical CSI cells; labels in brackets denote the lower cell, which differs only in its connection to the negative DC rail; (b) the assembled hardware setup; (c) measured line-to-line voltages, phase currents and the encoder signal with a fan motor load at 100\,krpm.}
	\label{BiGaN_CSI_Setup_n_waveforms_fig}
\end{figure*}

\begin{table}[t]
	\centering
	\caption{Validation of the extracted loop inductances.}
	\label{tab_ring_validation}
	\footnotesize
	\setlength{\tabcolsep}{5pt}
	\begin{tabular}{c|ccc|c|c}
		\hline
		& \multicolumn{3}{c|}{DPT ringing} & Q3D & Imp.\ analyser \\
		Loop & $f_\mathrm{meas}$ & $f_\mathrm{calc}$ & $L^{\ast}$ & $L$ & $L$ \\
		& (MHz) & (MHz) & (nH) & (nH) & (nH) \\
		\hline
		A--B & 42.2 & 41.8 & 15.6 & 15.92 & 13.1 \\
		A--C & 39.1 & 40.5 & 18.5 & 17.08 & 17.1 \\
		B--C & 38.2 & 39.9 & 19.4 & 17.66 & 19.0 \\
		\hline
	\end{tabular}\\[2pt]
	\parbox{0.95\columnwidth}{$^{\ast}$PCB inductance inferred from $f_\mathrm{meas}$ with $3C_\mathrm{oss}=810$\,pF, less 2\,nH of device and capacitor parasitics.}
\end{table}

The ringing frequency is governed by 
the total resonant loop inductance and the resonant capacitance formed by the three device output capacitances ($C_\mathrm{oss}$) in parallel. The device output capacitance at the operating $V_\mathrm{SS}$ was taken as a fixed value of $C_\mathrm{oss} = 270$\,pF per device \cite{infineon2025}. 
The total resonant inductance comprises the Q3D-extracted stray inductance together with the additional series parasitics within the loop (the internal inductance of the two BiGaN devices, assumed 1\,nH each) and the equivalent series inductance of the commutation capacitor (0.07\,nH each, reduced to 0.016\,nH by the parallel connection of the capacitors), contributing approximately 2\,nH in addition to the extracted loop inductance. Using these values, the ringing frequency was predicted and compared against measurement, as summarised in Table~\ref{tab_ring_validation}, with the measured ringing shown in Fig.~\ref{DPT_ringing_results_fig}.
The predicted and measured frequencies agree to within 5\% for all three loops. Since $f \propto 1/\sqrt{LC}$, the PCB inductances inferred from the measured ringing are 15.6, 18.5 and 19.4\,nH for loops A--B, A--C and B--C, deviating from the Q3D extraction by $-2.3$\%, $+8.1$\% and $+10.0$\%, respectively (Table~\ref{tab_ring_validation}). 
A preliminary impedance-analyser measurement on an unpopulated PCB with the device footprints shorted (OMICRON Bode~100, 20\,MHz) reproduces the same ordering, although its uncertainty is larger, since the inductance of the connecting lead, approximately four times that of the loop, must be compensated (Table~\ref{tab_ring_validation}). 

The DPT board was then extended to create a three-phase drive. As the CSI commutation loop is lateral, rather than along a half-bridge leg as in the VSI, two identical DPT boards could be connected to construct the drive.

\subsection{Test with Resistive Load}

Prior to motor testing, the drive was validated with a star-connected resistive load of 10\,$\Omega$ per phase. The DC link was set to 30\,V with a 20\,$\mu$H DC-link inductor, and the converter was switched at 100\,kHz using carrier-based PWM (CB-PWM) at a 500\,Hz fundamental output frequency, giving a switching-to-fundamental ratio of 200. The results are shown in Fig.~\ref{RloadTest_fig}. The three-phase output currents show a sinusoidal profile consistent with the CB-PWM modulation, with the DC-link current maintained continuously throughout, confirming correct commutation and logic operation. This validates converter and modulator operation at an elevated output frequency prior to connecting the machine.

\subsection{BiGaN Drive}

The drive is formed from two identical cells (Fig.~\ref{BiGaN_CSI_Setup_n_waveforms_fig}a). The upper cell ($S_1$, $S_3$, $S_5$) connects the phases to the positive DC rail and the lower cell ($S_2$, $S_4$, $S_6$) to the negative rail; the two cells share the same layout, components and orientation, and are joined only through the phase and DC-link connections (Fig.~\ref{BiGaN_CSI_Setup_n_waveforms_fig}b). The CSI drove a 100\,W high-speed PMSM with a fan motor load.
Fig.~\ref{BiGaN_CSI_Setup_n_waveforms_fig}c shows the measured phase currents and line-to-line voltages at the motor terminals. The motor was operated at 100\,krpm (1.67\,kHz fundamental, 200\,kHz switching, 13\,V / 10\,A DC link) using the near-state PWM proposed in \cite{CSI_singleStage}.
As expected from the CSI topology, the output filter capacitors produce smooth, near-sinusoidal voltages at the motor terminals with no high-$dv/dt$ transients, so no additional $dv/dt$ filter is required between the converter and the motor.
This experiment used no current or voltage sensors other than the encoder; with voltage and current feedback in closed-loop control, the voltage and current waveforms are expected to improve further.

%
\begin{figure}[!t]
	\centering
	\includegraphics[width=\columnwidth]{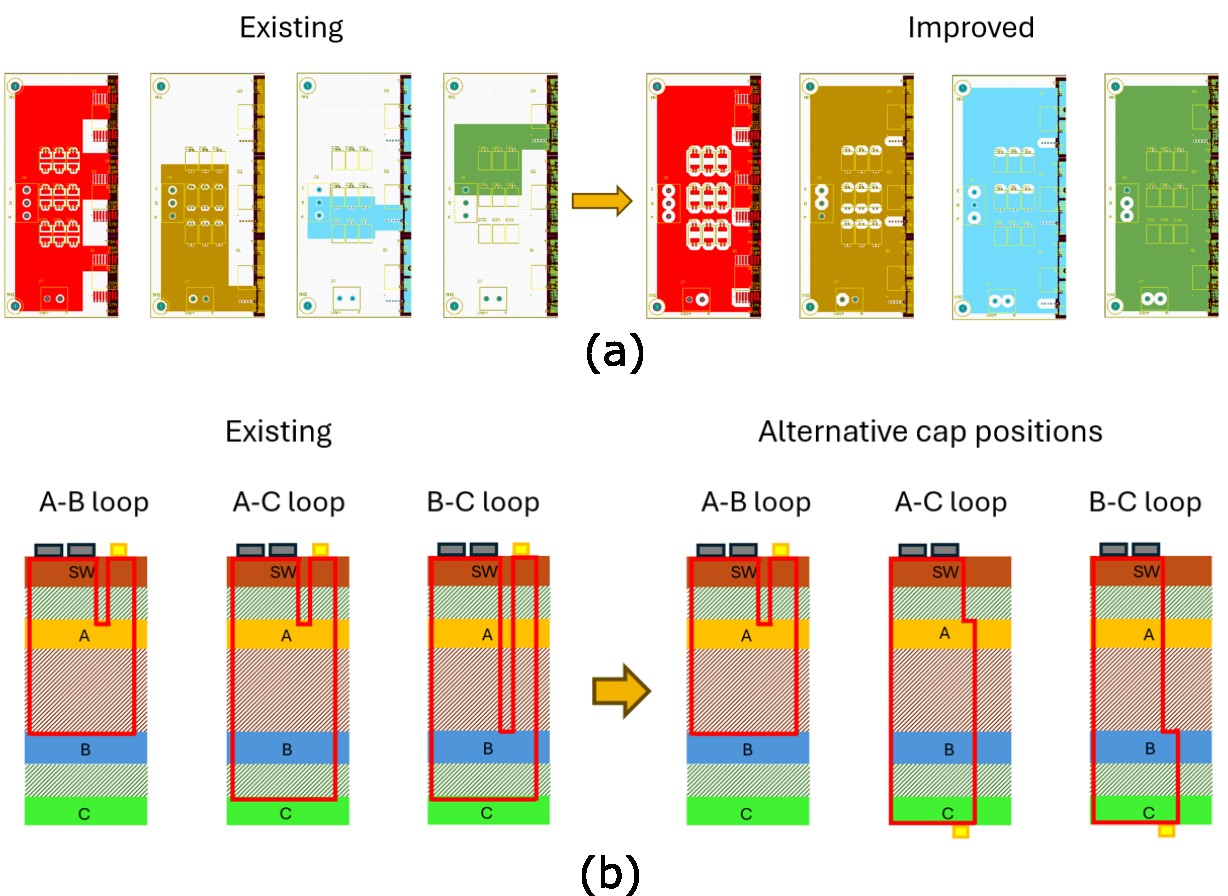}
	\caption{Model-guided layout improvement. (a) Copper layers, top to
	bottom (left to right), of the measured layout and the
	improved layout with continuous planes and improved coupling.
	 (b) Cross-sections of the three commutation loops with the existing loops (left) and the improved loops with the 
	A--C and B--C commutation capacitors relocated to the bottom layer (right).}
	\label{fig:layout_improve}
  \end{figure}
  
  \section{Model-Guided Layout Improvement}
  \label{sec:improvement}
  
  Having validated the Q3D extraction against the DPT
  (Table~\ref{tab_ring_validation}), the layout was refined in a model-guided loop: the
  extraction identifies the dominant contribution to the loop inductance, a
  targeted change is made in the PCB layout, and the modified layout is
  re-extracted to verify the predicted effect. Two such iterations are
  reported here, summarised in Fig.~\ref{fig:layout_improve} and
  Table~\ref{tab:layout_improve}. In the measured layout, the copper removed
  beneath the devices interrupts the return planes, motivating the
  restoration of continuous planes (Section~\ref{sec:improve_coupling}); the
  resulting inductances then scale with the summed vertical separation
  $d_v$, identifying capacitor placement as the remaining lever
  (Section~\ref{sec:improve_caps}).

  \subsection{Return-Path Coupling}
  \label{sec:improve_coupling}
  In the measured prototype, copper beneath the devices was removed on all
  layers to give access for the Rogowski coils and to avoid unnecessary material use 
  (Fig.~\ref{fig:layout_improve}a, existing). Since the top-cooled package
  leaves all layers beneath the devices free, these areas can instead carry
  the commutation current. Restoring continuous planes on all four layers
  (Fig.~\ref{fig:layout_improve}a, improved), with all other geometry and
  Q3D settings unchanged, reduces the extracted loop inductances from
  15.9--17.7\,nH to 3.1--5.1\,nH, and the AC resistances from
  27--35\,m$\Omega$ to 19--23\,m$\Omega$ (Table~\ref{tab:layout_improve}).
  The penalties are the loss of Rogowski-coil access, so device current must be measured by other means if required, and a higher inter-layer stray capacitance.
  
  With the lateral contribution suppressed, the improved inductances scale
  approximately linearly with the summed vertical separation $d_v$ of each
  loop (the total vertical path of its two excursions, measured between layers), $L \approx k\,d_v$ with $k \approx 0.94$\,nH/mm (least-squares fit
  to the three loops). This quantitatively supports the mechanism identified
  in the simulation results (Fig.~\ref{Powerloop_SurfCurrent_fig}): the loop inductance is governed by the
  vertical excursions between the switch layer and the two phase layers,
  rather than by the lateral separation of the switches.
  
  \subsection{Capacitor Placement for Equal Vertical Loops}
  \label{sec:improve_caps}
  The reduction in inductance increases the relative asymmetry between the
  loops: loop B--C spans $d_v = 5.79$\,mm against 3.06\,mm for loop A--B,
  giving 5.12\,nH against 3.08\,nH. In absolute terms, however, the spread
  (2.0\,nH) is similar to that of the measured layout (1.7\,nH). The
  asymmetry can be reduced by relocating the A--C and B--C commutation
  capacitors to the bottom layer (Fig.~\ref{fig:layout_improve}b), so that
  each loop closes adjacent to its deeper phase layer. 
  This equalises the vertical extent of the three loops
  (Table~\ref{tab:layout_improve}). 
  Re-extraction gives 2.84, 3.12 and 4.25\,nH for loops A--B, A--C and B--C; loops A--B and A--C agree to within 8\% with the $\approx$2.9\,nH predicted by $L \approx k\,d_v$, while loop B--C, although reduced
  by 17\%, remains higher, indicating via and lateral contributions not captured by the scaling.
  As both cells use the same PCB, the relocated
  capacitors preserve the modular construction at the cost of double-sided
  assembly.
  
  \begin{table}[!t]
	\centering
	\caption{Vertical loop separation, AC resistance and stray inductance of
	the measured, improved and alternative-capacitor layouts.}
	\label{tab:layout_improve}
	\footnotesize
	\setlength{\tabcolsep}{2pt}
	\begin{tabular*}{\columnwidth}{@{\extracolsep{\fill}}c|cc|cc|cc|cc@{}}
	  \hline
	  & \multicolumn{2}{c|}{$d_v$ (mm)} & \multicolumn{2}{c|}{Measured}
	  & \multicolumn{2}{c|}{Impr.\ planes} & \multicolumn{2}{c}{Alt.\ caps} \\
	  Loop & Exist. & Alt. & $R_{ac}$ & $L$ & $R_{ac}$ & $L$ & $R_{ac}$ & $L$ \\
	  & & & (m$\Omega$) & (nH) & (m$\Omega$) & (nH) & (m$\Omega$) & (nH) \\
	  \hline
	  A--B & 3.06 & 3.06 & 30.8 & 15.92 & 18.8 & 3.08 & 16.1 & 2.84 \\
	  A--C & 3.39 & 3.13 & 34.6 & 17.08 & 23.0 & 3.53 & 18.6 & 3.12 \\
	  B--C & 5.79 & 3.13 & 27.4 & 17.66 & 21.2 & 5.12 & 16.4 & 4.25 \\
	  \hline
	\end{tabular*}
\end{table}

%
\section{Conclusions and Future Work}
A three-phase monolithic-BiGaN CSI is presented with a modular construction of two identical single-cell PCBs. The commutation loop stray inductance scales with the summed dielectric separations, which predicts the ordering $L_\mathrm{AB} < L_\mathrm{AC} < L_\mathrm{BC}$. The loop inductances extracted in Ansys Q3D were validated on all three commutation loops by a CSI-specific double pulse test, with ringing frequencies agreeing within 5\% and inferred inductances within 10\%, and the modular boards were demonstrated driving a high-speed PMSM at 100\,krpm. 
Using the validated extraction, restoring continuous return planes beneath the top-cooled devices reduces the loop inductances to 3.1--5.1\,nH, comparable to the 3--4\,nH reported for optimised GaN CSI layouts \cite{ref_stony}, \cite{hassan2024jestpe}, while preserving the modular construction; relocating the commutation capacitors further reduces them to 2.8–4.3\,nH. These results indicate that low commutation-loop inductances can be obtained without a geometrically symmetric layout, through layer assignment, return-plane coupling and capacitor placement, while the switches remain laterally arranged on two identical PCBs.
Future work will evaluate BiGaN performance with the improved layout at higher DC-link voltage, where the switching-loss and $dv/dt$ benefits become measurable. 

\section*{Acknowledgment}
This work was supported by the Engineering and Physical Sciences Research Council (EPSRC) [grant number EP/Z536295/1].


\end{document}